\documentclass[aps,prl,reprint,superscriptaddress,nofootinbib]{revtex4-2}
\usepackage[utf8]{inputenc}
\usepackage[T1]{fontenc}
\usepackage{graphicx}
\usepackage{amsmath,amssymb}
\usepackage{xcolor}
\PassOptionsToPackage{hyphens}{url}
\usepackage[colorlinks=true,linkcolor=blue,citecolor=blue,urlcolor=blue]{hyperref}
\makeatletter
\g@addto@macro{\UrlBreaks}{\do\a\do\b\do\c\do\d\do\e\do\f\do\g\do\h\do\i\do\j\do\k\do\l\do\m\do\n\do\o\do\p\do\q\do\r\do\s\do\t\do\u\do\v\do\w\do\x\do\y\do\z\do\0\do\1\do\2\do\3\do\4\do\5\do\6\do\7\do\8\do\9}
\makeatother
\AtBeginDocument{\raggedbottom\setlength{\parskip}{0pt plus 0pt}}
\begin{document}
\renewcommand{\tablename}{Extended Data Table}
\renewcommand{\thetable}{\arabic{table}}
\title{Scalable photonic neural processing on networking chiplets}
\author{Mitsumasa Nakajima$^{*}$}
\affiliation{Device Technology Labs., NTT, Inc., 3-1 Morinosato-Wakamiya, Atsugi, Kanagawa, Japan}
\author{Hidetaka Nishi$^{*}$}
\affiliation{Device Technology Labs., NTT, Inc., 3-1 Morinosato-Wakamiya, Atsugi, Kanagawa, Japan}
\author{Yasuhiro Fujiwara}
\affiliation{Communication Science Labs., NTT, Inc., 3-1 Morinosato-Wakamiya, Atsugi, Kanagawa, Japan}
\author{Taishi Sumiya}
\affiliation{Device Technology Labs., NTT, Inc., 3-1 Morinosato-Wakamiya, Atsugi, Kanagawa, Japan}
\author{Shiori Konisho}
\affiliation{Device Technology Labs., NTT, Inc., 3-1 Morinosato-Wakamiya, Atsugi, Kanagawa, Japan}
\author{Takuro Fujii}
\affiliation{Device Technology Labs., NTT, Inc., 3-1 Morinosato-Wakamiya, Atsugi, Kanagawa, Japan}
\author{Nikolaos-Panteleimon Diamantopoulos}
\affiliation{Device Technology Labs., NTT, Inc., 3-1 Morinosato-Wakamiya, Atsugi, Kanagawa, Japan}
\author{Satoshi Kawakami}
\affiliation{Faculty of Information Science and Electrical Engineering, Kyushu University, 744 Motooka, Nishi-ku, Fukuoka, Japan}
\author{Hideyuki Kawashima}
\affiliation{Faculty of Environment and Information Studies, Keio University, 5322 Endo, Fujisawa, Kanagawa, Japan}
\author{Takasumi Tanabe}
\affiliation{Faculty of Science and Technology, Keio University, Yokohama, Japan}
\author{Shinji Matsuo}
\affiliation{Device Technology Labs., NTT, Inc., 3-1 Morinosato-Wakamiya, Atsugi, Kanagawa, Japan}
\author{Toshikazu Hashimoto}
\affiliation{Device Technology Labs., NTT, Inc., 3-1 Morinosato-Wakamiya, Atsugi, Kanagawa, Japan}
\begin{abstract}
Modern large-scale artificial intelligence (AI) systems rely on thousands of electronic processors interconnected by optical communication networks, collectively operating as a single computer. Although these networks provide the bandwidth essential for distributed computing, they remain largely dedicated to transporting rather than processing information. Here we demonstrate a scalable and versatile photonic computing architecture based on optical networking chiplets, in which light serves as a medium for both communication and computation. We construct a programmable computing system integrating semiconductor membrane laser arrays, a reconfigurable Mach--Zehnder interferometer mesh and silicon photonic receivers, together with field-programmable electronics and error-tolerant software. By streaming both operands of matrix multiplication across wavelength, space and time, rather than storing weights in physical optical elements, the architecture enables computations between dynamically changing matrices. Using this physical system, we execute pretrained transformer language models with over 100 million parameters, including GPT-2 and OPT-125M, performing not only conventional linear projections but also both dynamic matrix products within the attention mechanism on photonic hardware. The same system supports diverse computing paradigms spanning deep learning, generative AI, spiking neural networks, reservoir computing, combinatorial optimization and probabilistic computing, and can switch between data transmission and computation along a common optical path. Expanding the wavelength and spatial dimensions together increases the number of parallel multiplications quadratically, whereas the number of input modulators grows only linearly. This allows computational throughput and energy efficiency to improve substantially by replicating chiplets without increasing the number of modulators on each chiplet. System-level modelling with projected device parameters predicts energy efficiencies of several tens of trillion operations per second per watt with several tens of chiplets. Our approach lays the foundation for optical in-network computing, in which electronic and photonic processors work collaboratively and optical networks evolve from communication infrastructure into computational fabrics.
\end{abstract}
\maketitle
{\renewcommand{\thefootnote}{}\footnotetext{$^{*}$These authors contributed equally to this work. Corresponding authors: Mitsumasa Nakajima (mitsumasa.nakajima@ntt.com) and Hidetaka Nishi (hidetaka.nishi@ntt.com).}}
The rapid advances in deep learning and large language models (LLMs)~\cite{B1,B2} are transforming the architecture of computing systems. Rather than relying on a single powerful processor, modern artificial intelligence (AI) systems distribute computation across thousands of electronic processors, interconnected by high-bandwidth communication networks and collectively operating as a single computer~\cite{B4,B5,B6}. As AI models increase in size, the movement of data between processors becomes an increasingly important determinant of system performance, scalability and energy consumption~\cite{B4,B5,B6,R5}. Optical communication is therefore becoming an integral part of computing infrastructure, with emerging technologies such as co-packaged optics and optical input/output chiplets bringing wavelength-multiplexed optical links into close proximity to electronic processors~\cite{B7,B8}. Nevertheless, communication and computation remain largely separate functions: optical networks transport information, whereas electronic processors perform the computations. This raises a fundamental question: can the optical networks that connect processors themselves become an integral part of the computational system? Recent advances in electronic in-network computing have demonstrated that offloading collective operations, such as gradient aggregation, to programmable switches and smart network interface cards can substantially reduce communication traffic and host-processing overhead, thereby accelerating distributed AI workloads~\cite{INC1,N39,INC2,INC3}. Early efforts have also explored the use of light for collective aggregation in distributed AI systems~\cite{B10}. These developments motivate a broader opportunity: exploiting the computational capabilities of light within communication networks to perform the arithmetic operations at the heart of AI itself.

Matrix multiplication, which accounts for much of the computational workload in modern AI~\cite{B3}, offers a particularly attractive opportunity for exploiting the computational capabilities of light. Optical signals can be multiplied and accumulated through physical processes involving modulation, propagation and detection, exploiting parallelism across wavelength, space and time. This physical parallelism offers a route towards femtojoule-scale computational energy through the amortization of electro-optical conversion costs over many arithmetic operations~\cite{N1,N2,N3,N4}. However, translating these physical advantages into scalable computing systems that can operate within modern AI infrastructure remains a major challenge~\cite{B9}. Over the past decade, diverse photonic computing architectures have been developed, including programmable interferometer meshes~\cite{N5,N6,N7,N8}, microring and phase-change weight banks~\cite{P9,P11,N10}, frequency-comb-based processors~\cite{P11,N11}, diffractive optical systems~\cite{P3,P4} and coherent optical processors~\cite{P6,P7}. Despite these advances, the fundamental question of how to scale photonic computing beyond individual optical devices while maintaining the programmability and versatility of electronic computers remains largely unresolved.

One fundamental limitation arises from how mathematical operations are mapped onto physical devices. In many existing photonic processors, the elements of a weight matrix are represented by the physical states of programmable optical devices. Consequently, directly implementing an $N \times N$ matrix generally requires $N^2$ programmable elements, whose integration, calibration and control become increasingly challenging as the matrix grows. For example, a single 4,096 $\times$ 4,096 projection matrix in a modern language model~\cite{N33} contains approximately 17 million weights. Moreover, because the optical devices representing these weights are typically reconfigured much more slowly than the input data, such architectures are naturally suited to multiplication by static matrices but are less suited to operations involving two rapidly changing matrices. This distinction is particularly important for transformer models~\cite{VAS17}, in which attention relies on matrix products between dynamically generated queries, keys and values. Scaling photonic computing to modern AI workloads therefore requires not only advances in photonic integration but also a fundamentally different way of representing and processing matrices.

A further challenge lies in integrating photonic devices into a complete computing system. Many experimental photonic processors rely on laboratory instruments to generate input signals and acquire computational results, limiting their ability to continuously execute large neural networks. Consequently, demonstrations of physical neural networks have predominantly focused on small-scale models and benchmark tasks~\cite{P3,P5,N23,N24,N22} (Fig. 1e and Supplementary Note 1). Even in a recent large-scale photonic AI accelerator, the optical hardware primarily distributes input signals, whereas the weighting of dot products is performed in analog electronics~\cite{P1}. Furthermore, photonic computing has been explored for diverse computing paradigms, including spiking neural networks~\cite{N9}, reservoir computing~\cite{N15,N16} and combinatorial optimization~\cite{P5,P2}, but these have generally been implemented using different, often specialized hardware architectures. The challenge is thus to transform photonic computing from a collection of specialized devices into a scalable and versatile computing platform capable of executing modern AI workloads through hardware--software co-design.

Here we introduce a photonic computing architecture that addresses these challenges by repurposing the building blocks of optical communication networks (Fig. 1). Building on our earlier work on hyperspectral photonic tensor cores~\cite{N17}, we map both operands of matrix multiplication onto optical data streams distributed across wavelength, space and time, rather than storing a matrix in an array of programmable optical devices. This approach enables $M \times N$ parallel multiplications using only $M + N$ input modulators, while accommodating the inner dimension of matrix multiplication in the temporal domain. Because the computations are performed through intensity modulation, independently fabricated chiplets can cooperate without requiring a shared optical phase reference. Under balanced expansion of the wavelength and spatial dimensions, the computational throughput grows quadratically, whereas the resources required for input modulation grow only linearly. By amortizing the energy cost of input modulation and data movement over an increasing number of arithmetic operations, our architecture provides a route towards substantially improving both computational throughput and energy efficiency simply by adding chiplets, without increasing the number of modulators on individual chips. Crucially, this architecture exploits photonic devices and manufacturing platforms already developed for high-speed optical communication, providing a route towards integrating photonic computing into emerging optical interconnect architectures.

To demonstrate this concept experimentally, we construct a photonic computing system integrating indium phosphide-on-silicon membrane laser arrays, a programmable silica Mach--Zehnder interferometer mesh and silicon photonic receivers, together with a field-programmable gate array and a software stack for error-tolerant computation. Using this physical system, we execute pretrained transformer language models with over 100 million parameters, including GPT-2~\cite{GPT2} and OPT-125M~\cite{OPT22}, performing not only weight--activation multiplications but also both dynamic matrix products of the attention mechanism on the photonic hardware, while retaining selected numerically sensitive operations in electronics. We further demonstrate that the same hardware can execute diverse workloads spanning image recognition, generative AI, Ising optimization, probabilistic computing, spiking neural networks and reservoir computing. Finally, we demonstrate that the same optical path can switch between data transmission and computation. These results establish a pathway beyond standalone photonic accelerators towards a distributed computing infrastructure in which electronic computing, photonic computing and optical communication are seamlessly integrated, enabling a new paradigm of optical in-network computing.

\section{Results}

\subsection{Scalable photonic computing with networking chiplets}

The proposed architecture uses the same photonic networking hardware for two distinct functions: communication between computing nodes and matrix computation across the network. Figure 1a illustrates operation in the communication mode. Each computing node comprises an electronic processor, a wavelength-division-multiplexed (WDM) transmitter based on membrane directly modulated lasers (DMLs), and a receiver comprising Mach--Zehnder modulators (MZMs), wavelength demultiplexers and photodetectors. A programmable Mach--Zehnder interferometer (MZI) mesh interconnects the nodes and is configured as an optical switch, routing each transmitter to a selected receiver. The receiver-side MZMs are held at fixed biases without data-dependent drive signals, allowing the incoming optical signals to be detected and decoded as in a conventional WDM link.

\begin{figure*}[!tp]
\centering
\includegraphics[width=\textwidth,height=0.65\textheight,keepaspectratio]{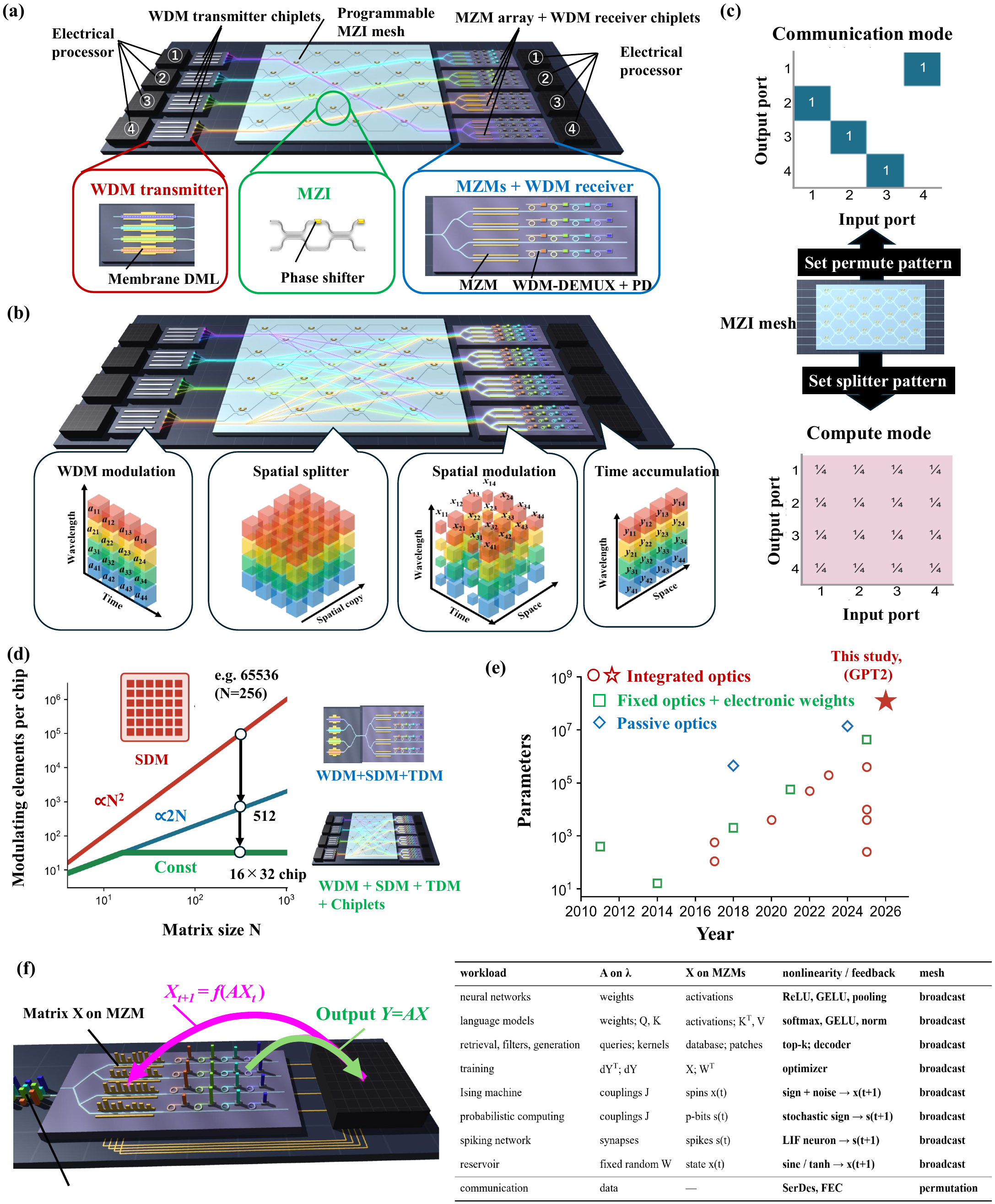}
\setcounter{figure}{0}
\caption{\textbf{Photonic neural processor on networking chiplets.} \textbf{a}, Communication mode of the optical network. Four computing nodes, each comprising an electronic processor, a WDM transmitter based on membrane DMLs and a receiver comprising an MZM array, wavelength demultiplexers and photodetectors, are interconnected through a programmable MZI mesh. The mesh is configured as an optical switch to route transmitters to selected receivers. Receiver-side MZMs are held at fixed biases without data-dependent drive, and the received symbols are decoded for communication. Insets illustrate the transmitter, a phase-tunable MZI in the mesh and the receiver. \textbf{b}, Computation mode of the same optical network, implementing the matrix product $Y=AX$. The MZI mesh is reconfigured to broadcast the wavelength-multiplexed data streams encoding the rows of $A$ across the spatial channels. The receiver-side MZMs are driven by time-varying signals encoding the columns of $X$, multiplying the signals on all wavelengths in each channel. Wavelength-resolved detection and temporal accumulation yield $y_{ij}=\sum_k a_{ik}x_{kj}$. \textbf{c}, Mesh transfer-matrix settings for the two modes: a permutation for point-to-point communication and uniform power distribution for matrix computation. \textbf{d}, Scaling of the number of modulating elements per chip with matrix dimension $N$: quadratic for a directly mapped weight-stationary array, linear for the proposed wavelength--space--time mapping on a single chip, and constant for its partitioning into fixed-size chiplets (illustrative allocation of 16 $\times$ 32 elements per chip). The comparison concerns modulating elements, not the total number of detectors or electronic readouts. \textbf{e}, Number of model parameters in experimental physical neural networks as a function of publication year, categorized by integrated optics with programmable weights, fixed optics with electronic weights, passive optics and this work (GPT-2). Data from the compilation in ref.~\cite{N22} (Table S6) and refs.~\cite{N7,P9,P3,P4,P5,N23,P1,N15,P2}. Model parameter counts compare demonstrated problem sizes, rather than optical operation counts or the degree of electronic assistance. \textbf{f}, Reconfigurable computation through an optoelectronic feedback loop. The optical matrix product is followed by an electronic nonlinearity, allowing iterative computations of the form $X_{t+1}=f(AX_t)$. The table summarizes representative operands, nonlinearities or feedback operations, and mesh settings for different workloads. Panels a, b and f include rendered illustrations.}
\label{fig1}
\end{figure*}

The same hardware operates as a matrix processor in the computation mode (Fig. 1b). Instead of routing the signals to individual destinations, the MZI mesh is configured as a broadcast network that distributes the wavelength-multiplexed signals across the receiving spatial channels. The receiver-side MZMs are now driven by a second set of time-varying electrical signals, multiplying the optical signals carrying one matrix by those encoding the other. The products are wavelength-demultiplexed, detected and accumulated in time. The two mesh configurations correspond to a permutation and a uniform power distribution, respectively (Fig. 1c). Thus, the mesh configuration and the presence or absence of data-dependent modulation at the receiver distinguish the two operating modes. The same lasers, optical interconnect, wavelength demultiplexers and photodetectors are used in both modes, with the electronic circuitry configured either to recover transmitted symbols or to accumulate computational results.

Consider the matrix product $Y=AX$, where $A\in\mathbb{R}^{M\times K}$ and $X\in\mathbb{R}^{K\times N}$. Each row $i$ of $A$ is encoded as the sequence $a_{i1},\ldots,a_{iK}$ on a different wavelength $\lambda_i$ (hyperspectral mapping~\cite{N17}). These $M$ wavelengths are multiplexed and replicated across $N$ spatial channels. A broadband modulator in channel $j$ then imposes the sequence $x_{1j},\ldots,x_{Kj}$ on all wavelengths simultaneously. Wavelength demultiplexing and photodetection separate the resulting $MN$ product streams. Summing each stream over the $K$ time steps yields the corresponding element of the output matrix,

\begin{equation*}
y_{ij}=\sum_{k=1}^{K} a_{ik}x_{kj}.
\end{equation*}

Thus, $M+N$ input modulators enable $MN$ parallel multiplications per symbol; the inner dimension of the matrix product is accommodated in time rather than by additional programmable optical weights. As both operands are streamed at the symbol rate, the architecture can compute products between two rapidly changing matrices, such as those required by transformer attention, as readily as products between weights and activations. The products are encoded in optical intensity rather than in optical field amplitude, so the chiplets need not share a stable optical phase reference. Only the symbol timing must be aligned, enabling the processor to be assembled from independently fabricated chiplets connected by fibres or waveguides.

This mapping changes the relationship between integration density and computational capacity (Fig. 1d). For a square matrix product ($M=N=K$), the number of multiply--accumulate operations (MACs) scales as $N^3$, whereas the number of input electro-optic symbol conversions scales as $N^2$, up to a constant associated with signed encoding. The input-conversion cost per MAC therefore decreases approximately as $1/N$, provided that the per-conversion energy remains fixed (Supplementary Note 2 and Supplementary Table 4). Whereas directly mapping an $N\times N$ matrix onto a weight-stationary optical array generally requires $N^2$ programmable weight elements, our mapping requires only $2N$ input modulators. These modulators can be distributed across chiplets of fixed size, allowing the matrix dimensions to grow without increasing the number of modulators on individual chips. Scaling the parallel output plane nevertheless requires one photodetector and readout channel per wavelength and lane, together with the corresponding optical power; these are included in the system-level analysis (Discussion). The architecture offers four complementary dimensions along which to scale: the number of wavelengths per transmitter chiplet, the number of spatial lanes per receiver chiplet, the number of chiplets, and the symbol rate. Modular fabrication and testing also allow the processor to benefit from the device technologies and manufacturing ecosystem developed for optical communications.

Relative to a conventional WDM link, the main additions for computing are on the receiver side: parallel broadband modulators and wavelength-resolved readouts for the individual output streams. An integrating receiver could accumulate products before digitization, reducing the required readout rate in computation mode; the present proof-of-concept system performs this accumulation digitally after sampling. At the transmitter, DAC-based optical modulators can generate analog operand levels in place of communication-coded symbols (Supplementary Notes 4 and 8). Mode reconfiguration requires changes to the MZI mesh settings, receiver-side modulator drive and electronic signal processing (Supplementary Notes 6 and 8). Possible hardware configurations for collective operations and other use cases are described in Supplementary Notes 3 and 5. Because the photonic hardware performs programmable matrix products, the choice of matrix, electronic nonlinearity and feedback determines the computation, allowing the same hardware to support several distinct computing paradigms (Fig. 1f). We compare the architecture with previous photonic computing approaches in Supplementary Note 1 and compare experimentally demonstrated model sizes in Fig. 1e.

\subsection{Experimental implementation of the photonic computing system}

To demonstrate the proposed architecture as a computer, rather than as a collection of optical devices, we constructed a programmable photonic computing system combining three types of fabricated photonic chiplets, a radio-frequency system-on-chip (RFSoC) FPGA-based execution engine and a software programming interface (Fig. 2a,b). The photonic hardware performs the parallel arithmetic, the FPGA orchestrates the flow of data and the execution of optical matrix operations, and the software specifies the computational workload. This system-level integration allows matrix-multiplication requests issued from software to be executed on the photonic hardware, with the computational results returned in numerical form, without requiring the user to generate or process optical waveforms manually for each operation.

\begin{figure*}[!tp]
\centering
\includegraphics[width=\textwidth,height=0.72\textheight,keepaspectratio]{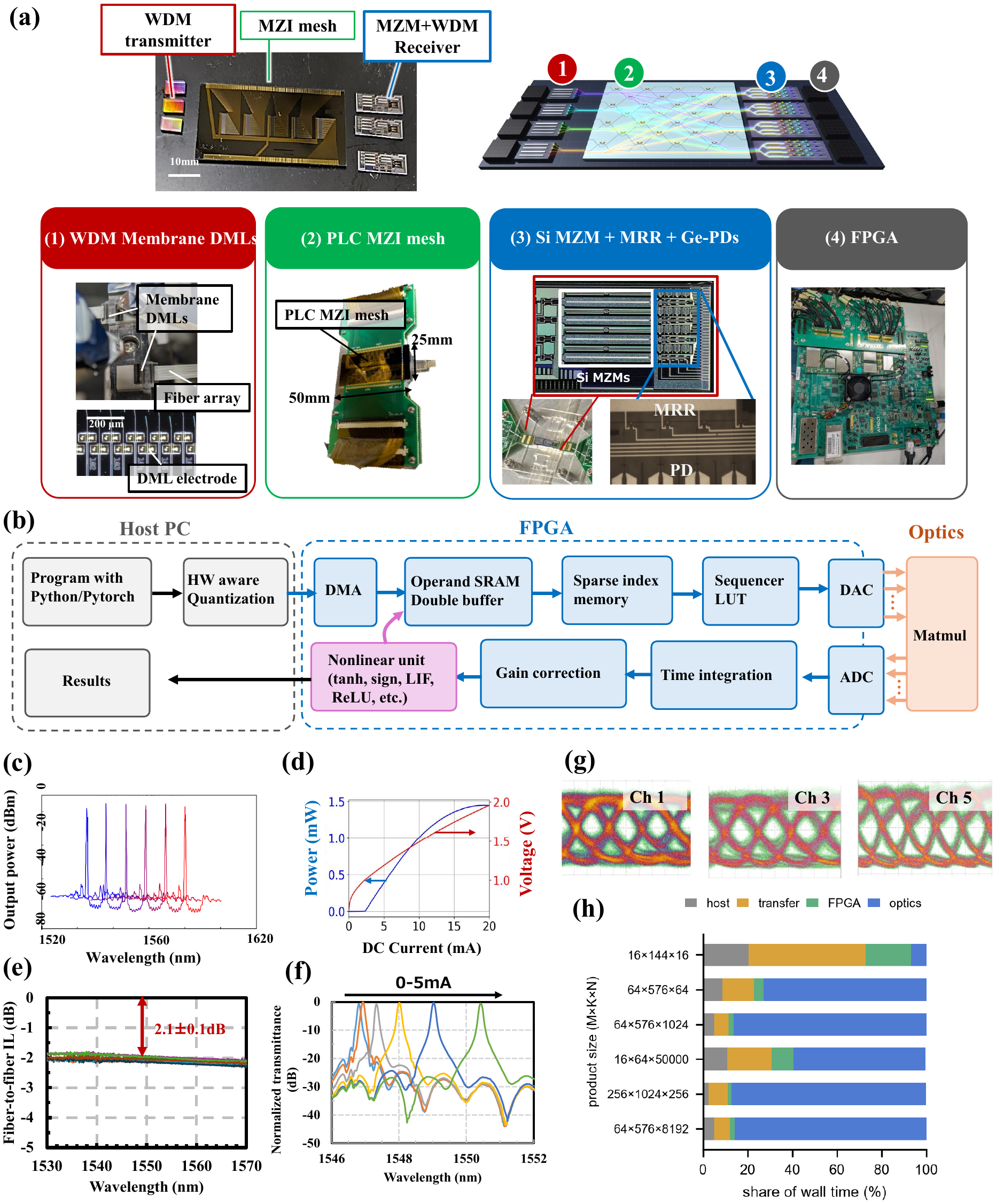}
\setcounter{figure}{1}
\caption{\textbf{A programmable photonic computing system integrating optical chiplets, an FPGA execution engine and a software stack.} \textbf{a}, Experimental realization of the photonic computing system, comprising (1) an InP-on-silicon membrane DML array, (2) an 8 $\times$ 8 silica planar-lightwave-circuit MZI mesh, (3) a silicon photonic receiver with MZMs, microring demultiplexers and germanium photodetectors, and (4) an RFSoC FPGA board implementing the electronic execution engine. Scale bar, 10 mm (as indicated). \textbf{b}, Hardware--software execution architecture. Software-defined matrix operations are translated into a sequence of optical computations through host-side quantization, direct memory access (DMA), double-buffered operand memory, sparse-index memory and look-up-table-based symbol sequencing. Digitized optical products are accumulated and corrected electronically; programmable nonlinear processing and feedback enable iterative computation on the board. The architecture exposes the photonic matrix processor as a software-callable computing primitive. \textbf{c}, Optical spectra of the membrane DML array. \textbf{d}, Optical output power and voltage of a membrane DML as a function of injection current. \textbf{e}, Fibre-to-fibre loss of the programmable MZI mesh across 1,530--1,570 nm. \textbf{f}, Transmission spectra of a receiver microring for heater currents from 0 to 5 mA. \textbf{g}, DML eye diagrams at 20 GBaud. \textbf{h}, Breakdown of the end-to-end execution time of a software-defined matrix-product operation into optical processing, FPGA processing, data transfer and host processing, measured for one lane as a function of product size. For large products, optical processing accounts for 86--87\% of the execution time, with end-to-end throughput reaching 87\% of the optical processing limit.}
\label{fig2}
\end{figure*}

Figure 2a shows the fabricated chiplets and the electronic execution engine. The WDM transmitter integrates six indium phosphide (InP)-on-silicon membrane DMLs~\cite{N17}, whose fibre-coupled outputs are combined by a 4:1 optical coupler. The lasers operate in single longitudinal modes across the C band (Fig. 2c,d) and exhibit open eye diagrams at 20 GBaud (Fig. 2g). A programmable 8 $\times$ 8 silica planar-lightwave-circuit MZI mesh based on the Clements architecture~\cite{N6} provides the optical interconnect, with a fibre-to-fibre loss of 2.1 $\pm$ 0.1 dB over 1,530--1,570 nm (Fig. 2e). In contrast to a weight-programmable MZI processor, the mesh distributes the wavelength-multiplexed signals rather than storing the elements of the computational matrix. The silicon photonic receiver integrates MZMs, thermally tunable microring demultiplexers (Fig. 2f) and 16 germanium photodetectors. The available radio-frequency probes limit electrical access in the present set-up to four laser inputs and four detector outputs; three channels are connected to the computing engine, with the fourth used for high-speed characterization (Methods).

A central component of the system is the FPGA-based execution engine, which converts software-defined matrix operations into synchronized sequences of optical multiplications and reconstructs the numerical results (Fig. 2b). The host partitions the inner dimension of each matrix product into groups of $G$ elements, normalizes the two operands independently within each group and encodes them using 8-bit values. Operands are transferred to the FPGA by direct memory access (DMA) and stored in double-buffered memories, allowing data transfer and execution to overlap. An on-board sequencer generates the synchronized drive signals for the membrane DMLs and receiver-side MZMs. Four-symbol encoding implements signed multiplication using non-negative optical intensities while suppressing the effects of offsets and slow drifts. The engine can also skip pruned weights using sparse-index memory. After digitization, the FPGA accumulates the detected products, restores the corresponding scales and combines the partial sums electronically, while pilot columns of known values track the gain of the analog link. A programmable nonlinear unit applies nonlinear functions and can feed the results back as new operands, allowing iterative computations to execute autonomously on the board without intervention from the host computer (Methods and Supplementary Note 11).

The associated software stack exposes this execution engine as a general matrix-multiplication primitive through a Python interface and as interchangeable computational modules within PyTorch. Consequently, a model originally developed for electronic hardware can be mapped onto the photonic processor by replacing its matrix-product operations, while retaining the surrounding digital operations and the original model structure. This abstraction separates the computational task from the physical details of the optical hardware and enables the same computing system to execute different AI models and computing paradigms without redesigning the photonic circuit.

To verify that the integration of photonic hardware, FPGA control and software provides a sustained computational data path, we measured the end-to-end execution time and its constituent overheads as a function of matrix-product size (Fig. 2h). For products larger than $6.7\times10^7$ MACs, one-lane end-to-end throughput reaches 87\% of the optical processing limit set by the symbol rate, signed encoding and inter-group gaps. For large products, optical processing accounts for 86--87\% of the execution time, whereas FPGA processing, data transfer and host processing account for approximately 2\%, 6--9\% and 3--5\%, respectively (Methods). Thus, the system executes software-defined matrix operations with an end-to-end throughput approaching the limit of the physical optical processor, rather than being dominated by electronic orchestration or host-side overheads. The resulting computing platform supports the end-to-end execution of AI workloads examined below.

\subsection{Communication--computation switching and software-enabled error-tolerant computing}

Two requirements are central to using optical networking hardware as a computational resource: the same optical path must reliably support both data transmission and computation, and the imperfect analog arithmetic must be sufficiently accurate to execute AI workloads. We experimentally address both requirements using the photonic computing system and its associated software stack (Fig. 3).

\begin{figure*}[!tp]
\centering
\includegraphics[width=\textwidth,height=0.68\textheight,keepaspectratio]{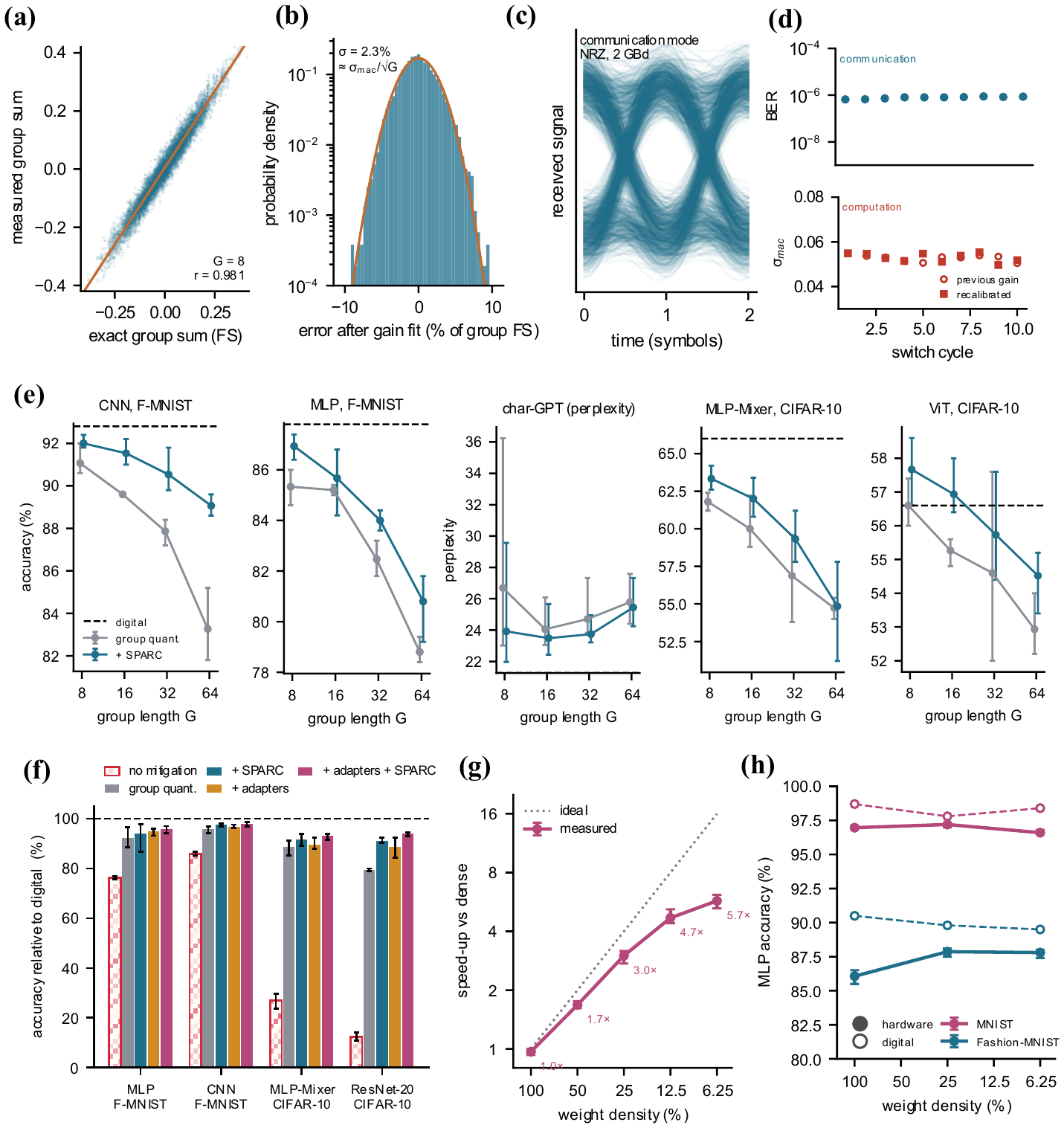}
\setcounter{figure}{2}
\caption{\textbf{Experimental communication--computation switching and software-enabled error-tolerant photonic computing.} \textbf{a}, Measured matrix-product group sums compared with their ideal digital counterparts for $G=8$. \textbf{b}, Distribution of residual errors following gain correction, showing an approximately Gaussian distribution with a standard deviation of 2.3\% of the group full scale. For independent MAC errors, the group-normalized standard deviation corresponds to $\sigma_{\mathrm{mac}}/\sqrt{G}$, where $\sigma_{\mathrm{mac}}$ is the equivalent standard deviation relative to a full-scale MAC. \textbf{c}, Received eye diagram of a 2-GBaud NRZ PRBS-7 signal transmitted through the same 1,547-nm optical path used for computation. \textbf{d}, Reliability of dual-mode operation over ten successive switches between communication and computation at a fixed optical operating point: pre-error-correction bit-error ratio in communication mode (top) and equivalent MAC error $\sigma_{\mathrm{mac}}$ at $G=8$ in computation mode, with the preceding gain retained or after recalibration (bottom). The stability of both metrics demonstrates the ability to switch between the two functions without recalibrating the optical link. \textbf{e}, Software-enabled recovery of inference quality across different neural-network architectures as a function of group length, comparing group-wise quantization alone with the addition of SPARC. Classification accuracy or perplexity is shown for each model. Points and error bars indicate the mean and range of repeated measurements. \textbf{f}, Model quality relative to the digital implementation without error mitigation (hatched) and with individual or combined mitigation strategies, demonstrating the complementary contributions of the software methods. \textbf{g}, Measured one-lane throughput relative to dense execution as a function of weight density for a 64 $\times$ 1,024 $\times$ 256 matrix product, with 16 non-zero weights per group. Dotted line, ideal inverse-density scaling. \textbf{h}, MNIST and Fashion-MNIST classification accuracy of a 784--256--10 perceptron pruned using the structured-sparse format, evaluated on the photonic processor (filled symbols) and in digital computation (open symbols). Data in g and h are the mean and range of three measurements.}
\label{fig3}
\end{figure*}

To test the dual-mode principle introduced in Fig. 1, we repeatedly switched the same physical optical path between communication and computation (Fig. 3c,d). In communication mode, the receiver-side MZM was held at a fixed bias, a microring selected the wavelength at 1,547 nm, and the FPGA generated and decoded a 2-GBaud non-return-to-zero (NRZ) pseudo-random binary sequence (PRBS-7). In computation mode, the receiver-side MZM was dynamically driven by the second operand, and the FPGA reconstructed the matrix products from the detected signals. Across ten successive switches between the two modes without changing the optical operating point, the pre-error-correction bit-error ratio remained between $6.5\times10^{-7}$ and $8.8\times10^{-7}$, well below the hard-decision forward-error-correction threshold of $3.8\times10^{-3}$. Equally importantly, the computation error remained stable: the equivalent error per full-scale MAC, $\sigma_{\mathrm{mac}}$, was 0.0525 $\pm$ 0.0013 when the gain from the preceding computation session was retained and 0.0530 $\pm$ 0.0020 after a 6-ms gain calibration (mean $\pm$ standard deviation). These values were obtained in a separate measurement series with 64 $\times$ 256 $\times$ 64 random products and therefore differ from the characterization in Fig. 3a,b (Methods). Thus, the same optical hardware could be repurposed from communication to computation without recalibrating the optical link or materially degrading either function. Electronic mode switching took a median of 3.9 $\mu$s, limited by the register writes of the board processor. This experiment validates dual-mode operation on a common optical path; switching the MZI mesh between routing and broadcast configurations across independently clocked nodes remains to be demonstrated.

Although the optical path can execute matrix products, its finite analog precision poses a challenge for practical AI computing. We characterized the arithmetic error using random matrix inputs: the measured group sums closely follow their digital counterparts (Fig. 3a), with approximately Gaussian residual errors after gain correction (Fig. 3b). For a group length of $G=8$, the standard deviation of these residuals is 2.3\% of the group full scale, corresponding to an equivalent full-scale MAC error $\sigma_{\mathrm{mac}}$ of 0.067, which is approximately independent of group length (Supplementary Fig. 19). For independent MAC errors, the standard deviation of the summed error normalized to the group full scale decreases approximately as $\sigma_{\mathrm{mac}}/\sqrt{G}$. Even at these error levels, successive analog matrix products can significantly degrade the accuracy of deep neural networks if no mitigation is applied.

Rather than relying solely on improving the physical precision of the photonic hardware, we compensate for its imperfections through hardware-aware software and complementary digital operations. The software stack combines three strategies (Supplementary Note 14). Group-wise quantization controls the dynamic range of the operands locally, reducing the impact of outliers on the resolution of the optical computation. Representative--residual decomposition (SPARC)~\cite{SPARC1} exploits correlations between activation vectors to reduce the amplitudes of residuals sent through the analog processor, thereby reducing the absolute errors introduced by optical multiplication. Finally, low-rank digital adapters (aLoRA), with rank 4 and less than 1\% of the model parameters, compensate for the effect of remaining computational inaccuracies through label-free self-distillation from the corresponding digital model. These methods address different origins of error and can be combined without modifying the photonic hardware.

The effectiveness of this approach is illustrated by a convolutional neural network (CNN). With group-wise quantization alone, increasing the group length from 16 to 64 reduces classification accuracy from 89.6\% to 83.3\%. Adding SPARC recovers the accuracies to 91.5\% and 89.1\%, respectively, thereby sustaining useful inference accuracy over a wider range of operating conditions (Fig. 3e). The combined error-mitigation strategies further improve model quality relative to digital computation and reduce variation across repeated measurements (Fig. 3f). This is important for scalable computation because larger groups allow the digital overhead of error mitigation to be amortized over more optical MACs. In simulations, reducing $\sigma_{\mathrm{mac}}$ from 0.06 to 0.015 increases the usable group length from 16 to 128 and reduces the additional digital operation count from 19\% to 2\% of the optical MAC count (Supplementary Note 12). These estimates concern arithmetic overhead rather than measured energy consumption. Together, the results show how hardware--software co-design turns imperfect analog optical arithmetic into a usable matrix-computing primitive, providing the foundation for executing larger and more complex AI models on the same physical processor.

The software-defined streaming architecture also enables acceleration of structured-sparse workloads. Rather than performing unnecessary multiplications by zero, the FPGA omits pruned weights and gathers the corresponding activation elements, shortening the optical symbol stream. With 16 non-zero weights retained per group, measured one-lane throughput increases by factors of 1.7, 3.0, 4.7 and 5.7 at weight densities of 50\%, 25\%, 12.5\% and 6.25\%, respectively, without increasing the measured product errors relative to dense execution (Fig. 3g). At a weight density of 6.25\%, a pruned multilayer perceptron achieves classification accuracies of 96.6 $\pm$ 0.2\% on MNIST and 87.8 $\pm$ 0.3\% on Fashion-MNIST, compared with digital accuracies of 98.4\% and 89.5\%, respectively (Fig. 3h and Supplementary Note 13). Thus, software and electronic control can exploit the flexibility of the optical architecture not only to mitigate analog errors but also to improve computational throughput according to the structure of the workload.

\subsection{Photonic LLM inference with dynamic attention}

A defining capability required of a versatile matrix processor is the ability to multiply two matrices that change dynamically during computation. This capability is particularly important for transformer language models~\cite{VAS17}, but is difficult to realize in conventional weight-stationary photonic processors, in which one operand is encoded in the physical states of optical devices that are typically reconfigured much more slowly than the input data. By contrast, our architecture streams both operands at the symbol rate, allowing the same photonic hardware to execute matrix products between two dynamically generated activations as readily as conventional weight--activation products.

\begin{figure*}[!tp]
\centering
\includegraphics[width=\textwidth,height=0.69\textheight,keepaspectratio]{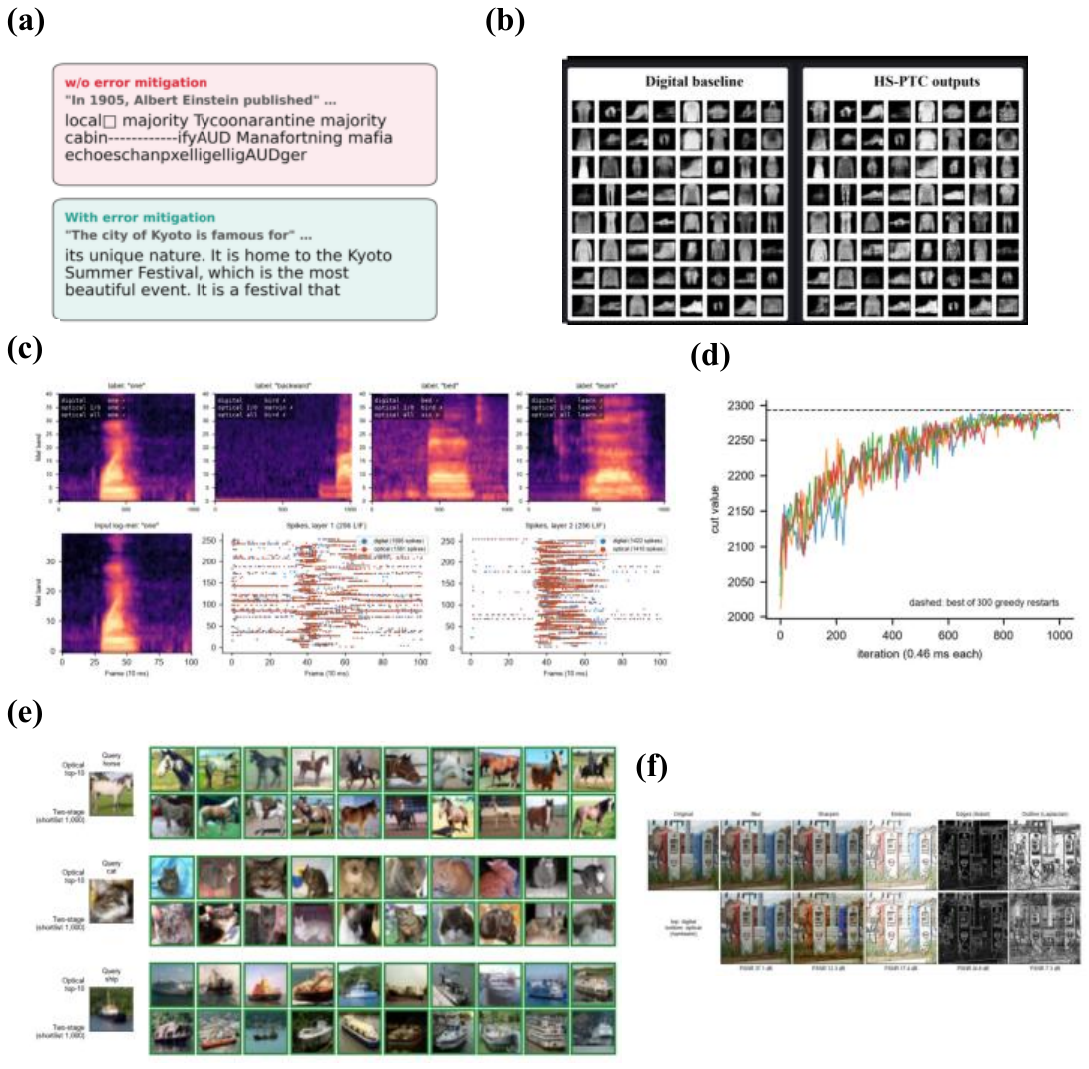}
\setcounter{figure}{3}
\caption{\textbf{Experimental realization of transformer attention and diverse computing paradigms on a common photonic platform.} \textbf{a}, Text generation by GPT-2 (124 million parameters) on the physical photonic computing system. The major transformer matrix products, including both dynamic matrix products within attention ($QK^{\mathsf{T}}$ and $AV$), are mapped onto the photonic hardware, with the selected electronic exceptions described in the text. Representative continuations without and with error mitigation illustrate software-enabled recovery of language-model performance. \textbf{b}, Generative AI: representative Fashion-MNIST images generated by a variational autoencoder (VAE) decoder evaluated digitally and on the photonic processor. \textbf{c}, Spiking computation: recurrent spiking neural network for recognition of 35 spoken words. Log-mel input representations and predicted labels are shown for digital execution, optical execution of the input and output layers, and optical execution of all matrix-product operations; example spike trains of both layers for the spoken word ``one'' are shown (digital, blue; optical matrix products, orange). \textbf{d}, Dynamical optimization: evolution of the cut value for a 128-node Max-Cut problem using the on-board Ising feedback loop, shown for four runs. Iteration time, 0.46 ms; dashed line, best result from 300 greedy restarts. \textbf{e}, Image retrieval: similarity calculations over 50,000 CIFAR-10 training images using the photonic processor. The top ten optically ranked images and the top ten obtained by digitally re-ranking 1,000 optically selected candidates are shown (green, same class as the query). Recall of the exact digital top ten is 64\% and 99.95\% when 1,000 and 5,000 candidates, respectively, are selected for re-ranking. \textbf{f}, Signal processing: convolution-based image filtering implemented using matrix products on the photonic processor, compared with digital outputs; peak signal-to-noise ratios are indicated. All photonic computations use the same hardware platform, with the software-defined operands and electronic processing configured for the respective applications. See Supplementary Note 17 and Supplementary Tables 13 and 14 for workload details.}
\label{fig4}
\end{figure*}

\begin{figure*}[!tp]
\centering
\includegraphics[width=\textwidth,height=0.60\textheight,keepaspectratio]{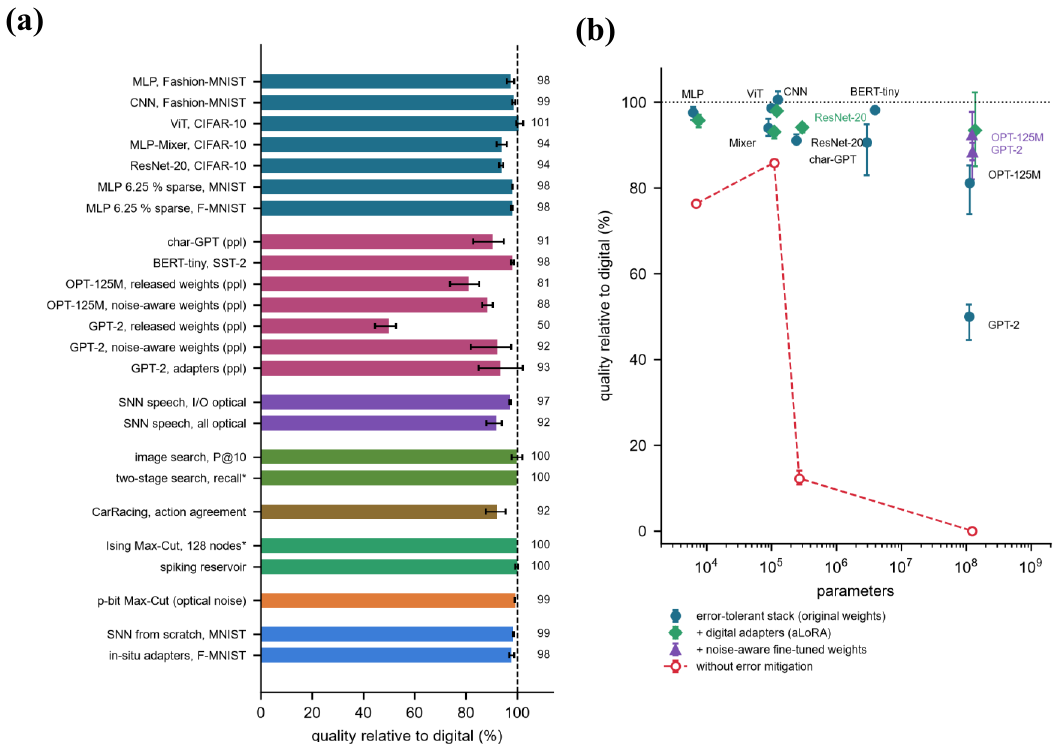}
\setcounter{figure}{4}
\caption{\textbf{Versatility and model-scale robustness of the programmable photonic computing system.} \textbf{a}, Experimental quality relative to the corresponding digital implementation across computational paradigms and applications executed on the same photonic platform: classification (including structured-sparse models), language modelling, speech recognition, retrieval, control, iterative optimization, probabilistic computing and training. The quality metric is defined separately for each workload (Extended Data Table 1). Points and whiskers indicate the mean and range of repeated measurements; an asterisk denotes a single measurement. For pretrained language models, relative quality is the digital perplexity divided by the optical-system perplexity on the same 256 WikiText-2 tokens ($G=8$, $R=1$, without repeated optical averaging). \textbf{b}, Relative model quality as a function of parameter count, spanning small neural networks through pretrained transformer language models with more than 100 million parameters. Each point represents one model and experimental condition. Blue, error-tolerant execution using group quantization, pilots and SPARC with the original or released model weights; purple, language models with noise-aware fine-tuned weights; green, models with digital low-rank adapters (aLoRA); red open symbols, execution without error mitigation. Points and whiskers denote the mean and range of repeated measurements. Language-model measurements use one optical evaluation per matrix product ($R=1$). The comparison illustrates the importance of the error-tolerant software stack for maintaining model quality as the computational workload grows.}
\label{fig5}
\end{figure*}

To demonstrate this capability on physical hardware, we executed two pretrained transformer language models, GPT-2 (124 million parameters)~\cite{GPT2} and OPT-125M (125 million parameters)~\cite{OPT22}, using the photonic computing system described in Fig. 2 (Figs. 4a and 5). Importantly, the optical computation was not restricted to the linear projections and feed-forward layers of the transformer. Both matrix products within the attention mechanism---the multiplication of queries and transposed keys ($QK^{\mathsf{T}}$) and the multiplication of attention weights and values ($AV$)---were mapped onto the photonic hardware. In both cases, neither operand is a fixed weight matrix: the relevant data streams are generated dynamically during inference and supplied to the transmitter and receiver modulators. The optical execution of these operations therefore provides direct experimental validation of the central capability of our streaming architecture at the scale of pretrained language models. Normalization, softmax and other nonlinear operations were performed electronically, as were selected matrix-product components corresponding to input channels with outlier activations (1\%) and products too narrow to fill a group.

We evaluated language-model perplexity on the same 256 WikiText-2 tokens used for the corresponding digital baseline (Fig. 5). With no repetition of matrix products ($R=1$), GPT-2 achieves perplexities of 2.01 times the digital baseline using the released weights, 1.02--1.22 times using weights fine-tuned with the measured noise model, and 0.98--1.18 times using low-rank adapters. OPT-125M achieves perplexities of 1.24 and 1.13 times the digital baseline with released and noise-aware weights, respectively. Repeating and averaging each matrix product four times improves OPT-125M with released weights to 1.05--1.12 times the digital perplexity. Representative text continuations generated by GPT-2 illustrate the impact of software compensation: the model generates coherent continuations with error mitigation, whereas its outputs are substantially degraded without it (Fig. 4a). These experiments demonstrate that the dynamic matrix arithmetic and error-tolerant software introduced in Figs. 1--3 can be combined to execute transformer inference on the physical photonic system.

To determine whether this capability extends across model architectures and scales, we also evaluated fully connected, convolutional and attention-based neural networks using the same photonic processor (Fig. 5 and Extended Data Table 1). On Fashion-MNIST, a multilayer perceptron and a CNN achieve classification accuracies of 85.7\% and 91.5\%, respectively (digital: 87.8\% and 92.8\%). On CIFAR-10, a vision transformer, an MLP-Mixer and ResNet-20 achieve accuracies of 56.9\%, 62.0\% and 87.0\%, respectively (digital: 56.6\%, 66.0\% and 92.5\%); the matrix products of all 22 layers of ResNet-20 are executed on the photonic processor. A character-level GPT achieves a perplexity of 23.5 (digital: 21.3), and BERT-tiny achieves a sentiment-classification accuracy of 81.5\% on the SST-2 development set (digital: 83.0\%).

Figure 5b summarizes the relationship between model size and inference quality. Without error mitigation, relative quality declines from 76--86\% of the digital implementation for the multilayer perceptron and CNN to 12\% for ResNet-20 and nearly zero for GPT-2. In contrast, with appropriate combinations of mitigation methods, models spanning approximately $10^4$--$10^8$ parameters retain 88--101\% of the corresponding digital quality, except for the language models with their released weights (50\% for GPT-2 and 81\% for OPT-125M). This difference reflects the increasing sensitivity of deep and wide networks to accumulated analog errors and to outlier activations, which degrade the effective precision of smaller values. By controlling local dynamic ranges, reducing the amplitudes of optical operands and compensating for the remaining inaccuracies, the software stack enables the same photonic computing hardware to be used for increasingly complex models without requiring a separate optical implementation for each network architecture.

\subsection{Versatility across computing paradigms on a single photonic platform}

Beyond executing different neural-network architectures, a central advantage of the proposed system is that it can realize fundamentally different computing paradigms using a common photonic hardware platform. The optical hardware implements a programmable matrix-product primitive, while the electronic execution engine can configure the nonlinearities, feedback and computational sequence in software (Figs. 1f and 2b). Consequently, the same physical photonic circuit can serve as a processor for feed-forward and recurrent neural networks, generative AI, spiking computation, dynamical optimization and probabilistic computing, rather than requiring a dedicated optical circuit for each computational paradigm (Figs. 4 and 5).

We first demonstrate the versatility of the platform across AI applications. A variational autoencoder (VAE) decoder generates Fashion-MNIST images that are visually similar to their digital counterparts (Fig. 4b). A convolutional policy trained by imitation learning controls the CarRacing environment frame by frame, selecting the same action as the digital policy in 92\% of frames. Beyond neural-network inference, the same matrix-computing primitive can be used directly for retrieval and signal processing. Image retrieval over 50,000 CIFAR-10 training images uses optically computed similarity scores, achieving a precision@10 of 91.6\%, compared with 91.7\% for the digital implementation (Fig. 4e). These optical similarity scores can also be used to select candidates for digital re-ranking. The processor applies convolution-based image filters (Fig. 4f and Supplementary Fig. 21), with a peak signal-to-noise ratio of 36 dB for blurring. The fidelity of different filters depends on the dynamic range of the kernel and on cancellation between positive and negative coefficients.

The electronic feedback and nonlinear processing capabilities allow the same photonic matrix processor to operate in the temporal domain, supporting computations that are not conventional feed-forward inference. A recurrent spiking neural network recognizes the 35 words in Google Speech Commands v2 with 83.5\% accuracy when its input and output matrix products are computed optically (digital: 85.8\%; Fig. 4c). When all matrix-product operations, including the recurrent products, are mapped onto the photonic processor, the accuracy is 79.8 $\pm$ 3.0\% (digital: 86.9\%). A spiking reservoir using leaky integrate-and-fire neurons attains an accuracy of 77.0 $\pm$ 0.5\%, matching the 77.0\% accuracy of the corresponding digital network.

The same optical matrix primitive can also be used to implement an iterative optimizer. The FPGA stores the operands and implements a programmable nonlinear feedback loop of the form $x_{t+1}=f(\alpha W x_t+\beta b+\xi_t)$ in conjunction with the optical matrix-computation path (Fig. 1f and Supplementary Note 19). Changing the operand matrix and nonlinear function configures the system as an Ising optimizer without modifying the physical optical circuit. For a 128-node Max-Cut instance, the on-board delay-dynamics Ising machine finds cuts of 2,289--2,293 across four runs, compared with 2,294 for the best of 300 greedy restarts, at an iteration time of 0.46 ms (Fig. 4d). In this case, the photonic hardware executes the coupling between dynamical variables instead of providing the weight--activation products of a neural network. This demonstrates how the same photonic processor can be programmed to implement a distinct computational paradigm through its electronic feedback loop.

The intrinsic fluctuations of the analog optical computation also provide a resource for probabilistic computing. Such randomness has been explored using stochastic devices and chaotic light~\cite{N31,N32}. Disabling the noise source in the FPGA and using the fluctuations of the optical computation as the only stochastic input, we obtain Max-Cut values of 2,275--2,278 in four runs, within approximately 0.8\% of the best value obtained by 300 greedy restarts. Repeated optical evaluation of the same input also produces Monte Carlo samples that reduce the expected calibration error of a classifier from 2.7\% to 1.1\% with 32 passes, without a separate hardware random-number source (Extended Data Table 1, Supplementary Table 15, Supplementary Note 19 and Supplementary Fig. 24b,c). The improvement is smaller than that of simulated Monte Carlo dropout, but illustrates that the same physical noise that must be compensated for in deterministic inference can be exploited constructively in probabilistic computations.

We further investigated the potential for learning using the photonic processor, rather than restricting it to inference with fixed pretrained weights. Re-estimating batch-normalization statistics from hardware outputs increases the accuracy of a three-layer Fashion-MNIST perceptron from 50.1\% to 84.1\%. Subsequently training rank-4 adapters by label-free self-distillation for 300 steps, with the forward matrix products performed on the photonic processor, improves the accuracy to 88.6 $\pm$ 0.9\% (digital: 90.7\%). When weight-gradient products are additionally evaluated optically, accuracy decreases to 76.6\%, highlighting the greater sensitivity of gradient computations to analog errors at the present precision (Supplementary Note 15). Taken together, the demonstrations summarized in Fig. 5a establish the versatility of a common photonic processor across neural-network inference, dynamic attention, spiking networks, optimization, probabilistic computing and learning. These computational modes are realized by changing the data streams, electronic control and software rather than by fabricating different optical circuits.

Finally, we verified parallel execution using the wavelength dimension of the architecture by operating three wavelength lanes simultaneously, each demultiplexed onto a separate photodetector (Supplementary Fig. 22). Inter-lane coupling is below $-$36 dB, and the product error of the best lane changes only from 4.2\% to 4.5\% of the maximum output when all three channels are illuminated. Three-lane operation reduces the optical processing time for a 256 $\times$ 1,024 $\times$ 256 matrix product by a factor of 2.97. The measured end-to-end wall time decreases by a factor of 1.9, because host and transfer overheads do not scale proportionally (Methods). Differences in laser characteristics and operating points increase the error of the weaker lanes and degrade the performance of deeper networks, underscoring the importance of equalization for larger multi-wavelength systems. Unless otherwise stated, workload results are based on repeated measurements (Methods).

\section{Discussion}

Our results suggest a different route towards scaling photonic computing: from increasing the complexity of individual optical processors to expanding a modular computing fabric. A particularly important consequence of our architecture is that computational throughput and energy efficiency can be improved by increasing the number of chiplets without increasing the number of modulators on individual chiplets. Unlike the replication of independent computing cores, in which computational throughput increases but arithmetic energy efficiency remains approximately unchanged, the chiplets in our architecture cooperate to form a larger matrix processor, allowing input data and electro-optic conversions to be shared across an increasing number of arithmetic operations.

\begin{figure*}[!tp]
\centering
\includegraphics[width=\textwidth,height=0.40\textheight,keepaspectratio]{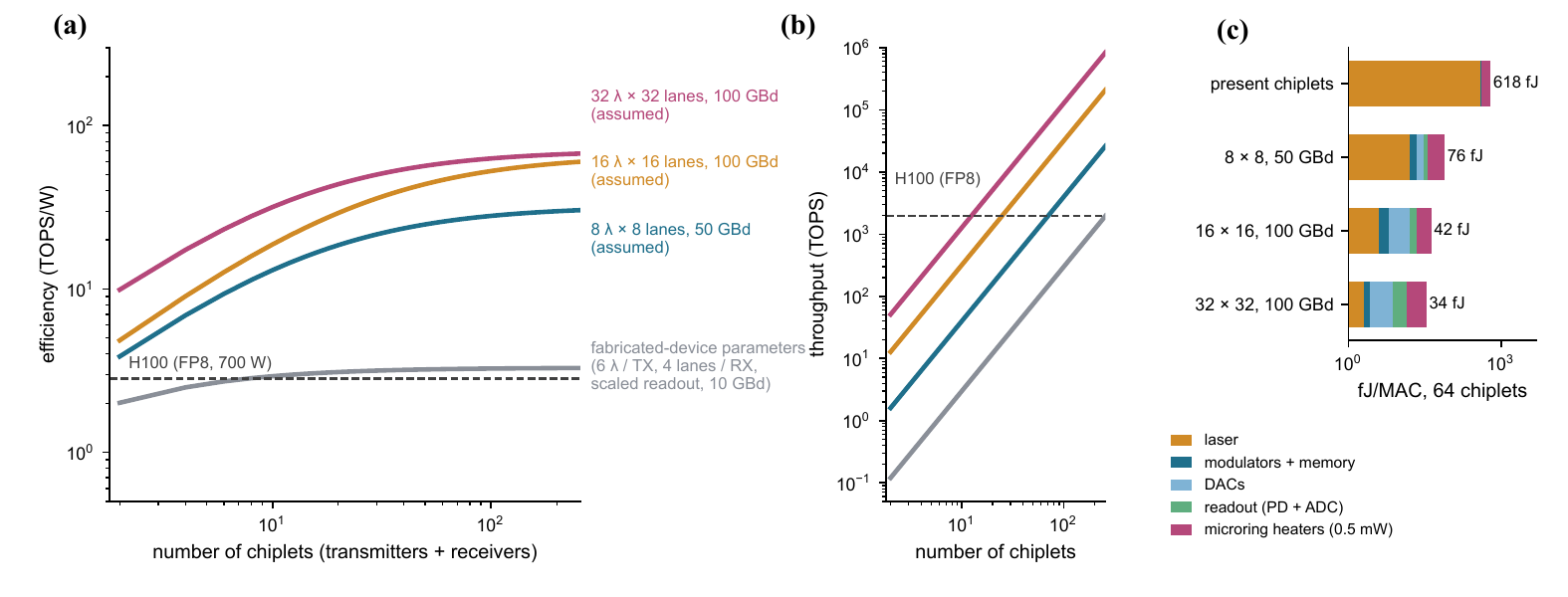}
\setcounter{figure}{5}
\caption{\textbf{Scaling computational throughput and energy efficiency by replicating photonic chiplets.} \textbf{a}, Modelled computational energy efficiency as a function of chiplet count. Each curve corresponds to a fixed number of wavelengths per transmitter chiplet, a fixed number of spatial channels per receiver chiplet and a fixed symbol rate: a configuration based on the fabricated chiplets (six wavelengths per transmitter chiplet and four spatial channels $\times$ four wavelength bands per receiver chiplet, modelled at 10 GBaud), and projected configurations with eight wavelengths and eight spatial channels at 50 GBaud, 16 wavelengths and 16 spatial channels at 100 GBaud, and 32 wavelengths and 32 spatial channels at 100 GBaud. The number of chiplets counts transmitter and receiver chiplets. Increasing the number of chiplets along an individual curve improves computational energy efficiency without increasing the number of modulators or the operating speed of individual chiplets; the number of photodetectors in each receiver chiplet grows with the total number of wavelengths. Dashed lines in a and b, the nominal peak performance of an NVIDIA H100 SXM GPU for reference (1,979 TFLOPS for dense FP8 tensor operations and a maximum TDP of 700 W, corresponding to 2.8 TOPS/W)~\cite{H100}. This comparison provides an indicative reference rather than a matched-precision or workload-level benchmark. \textbf{b}, Corresponding modelled peak optical arithmetic throughput as a function of chiplet count, illustrating the scalability of computational parallelism through modular expansion. \textbf{c}, Breakdown of modelled energy per multiply--accumulate operation by component for the different device configurations at 64 chiplets. The model assumes four symbols per signed multiply--accumulate operation and a group length of 64 for all configurations, 5-bit DACs at the symbol rate and 8-bit ADCs after integration of each group, both with an energy per sample that increases with the sampling rate, a photodetector readout energy of 0.4 pJ, and microring heaters of 0.5 mW per ring after post-fabrication trimming (Methods). All panels represent model-based estimates rather than measured whole-system performance. The higher-bandwidth and higher-density chiplet configurations represent projected device technologies.}
\label{fig6}
\end{figure*}

To quantify this scaling advantage, we modelled the computational throughput and energy efficiency as functions of chiplet count for several fixed per-chiplet configurations (Fig. 6 and Supplementary Note 7). The peak optical arithmetic throughput is given by
\begin{equation*}
T = \frac{2MNf_{\mathrm{sym}}}{c},
\end{equation*}
where $M$ and $N$ are the numbers of simultaneously processed wavelengths and spatial channels, respectively, $f_{\mathrm{sym}}$ is the symbol rate, and $c$ is the number of symbols required for each signed multiply--accumulate operation ($c = 4$ in the present implementation). A multiply--accumulate operation is counted as two arithmetic operations. Expanding both the wavelength and spatial dimensions by the same factor increases the number of parallel multiplications quadratically, whereas the number of input modulators and the amount of operand data required per symbol increase only linearly. Consequently, the input-conversion energy per arithmetic operation decreases in proportion to $(M + N)/(MN)$, provided that the energy per conversion remains unchanged. The readout, in contrast, grows with the number of products: each spatial channel requires one photodetector per wavelength, so that the receivers hold $MN$ photodetectors in total, and the optical power for signal distribution increases accordingly. Although the number of wavelength-resolved readout channels increases with computational parallelism, their bandwidth requirements are substantially lower than those of the input modulators and DACs when temporal integration is performed before digitization: each integrating receiver accumulates a group of $G$ signed products before digitization, reducing the required ADC sampling rate to $f_{\mathrm{sym}}/(cG)$ (39--390 MSa/s for the configurations in Fig. 6). This relaxes the requirements for high-speed electronic interfaces, and photodetectors lend themselves to large arrays, although large-scale integration of wavelength demultiplexers, photodetectors and readout circuitry remains necessary. The sharing of input resources therefore provides a physical mechanism for improving both computational throughput and energy efficiency through modular expansion, and the energy model below includes the readout and the optical power of all $MN$ channels.

Figure 6a,b illustrates the implications of this scaling principle. The number of chiplets counts both transmitter and receiver chiplets. Each curve represents a fixed transmitter design, a fixed number of spatial channels per receiver chiplet and a fixed symbol rate, such that improvements along an individual curve are achieved by increasing the number of chiplets rather than by increasing the number of modulators or the operating speed of individual devices; the number of photodetectors in each receiver chiplet grows with the total number of wavelengths. The energy model accounts for the optical sources, modulation and operand memory, digital-to-analog converters (DACs), photodetector readout and analog-to-digital converters (ADCs), and microring heaters, including the optical power required for signal distribution. The energy per sample of CMOS data converters increases with the sampling rate, so that their power rises faster than linearly with the symbol rate~\cite{WALDEN99}; we therefore model 5-bit DACs operating at the symbol rate and 8-bit ADCs operating at $f_{\mathrm{sym}}/(cG)$ with a rate-dependent energy per sample (Methods). All configurations use the four-symbol signed encoding of the present implementation ($c = 4$) and a group length of $G = 64$. The language-model experiments in this work used $G = 8$, and operating at $G = 64$ will require a lower optical computation error than that of the present hardware (Supplementary Note 12). The microring heaters are assumed to consume 0.5 mW per ring after post-fabrication trimming of the resonance wavelengths. Because one ring is required for each wavelength--lane pair, the heaters alone limit the efficiency to $2f_{\mathrm{sym}}/(cP_{\mathrm{ring}})$, where $P_{\mathrm{ring}}$ is the heater power per ring; reducing this power by trimming is therefore essential. For a configuration based on the specifications of the fabricated chiplets, comprising six wavelengths per transmitter chiplet and four spatial channels with four wavelength bands per receiver chiplet, modelled at 10 GBaud, the energy efficiency increases with chiplet count and approaches 3 TOPS/W, ultimately becoming limited primarily by laser power. For reference, a nominal four-product-channel configuration using the present device energy parameters at 4 GBaud yields an estimated efficiency of approximately 0.7 TOPS/W and a throughput of $7.5 \times 10^{-3}$ TOPS, including inter-group gaps (Supplementary Fig. 7). These values are model estimates rather than measurements of the present prototype.

The scaling advantage becomes more pronounced with projected improvements in photonic chiplet technology. For a fixed configuration with 16 wavelengths per transmitter chiplet and 16 spatial channels per receiver chiplet operating at 100 GBaud, the model predicts approximately 40 TOPS/W with 40 chiplets and approximately 60 TOPS/W with 256 chiplets, and a configuration with 32 wavelengths and 32 spatial channels approaches 70 TOPS/W. At these symbol rates, the microring heaters account for the largest share of the energy, and reaching 100 TOPS/W would require the heater power to be reduced to approximately 0.2 mW per ring or below, for example by improved thermal isolation of the rings. The energy breakdown at 64 chiplets (Fig. 6c) indicates that the dominant energy contributions progressively shift from the optical sources towards the microring heaters and the data converters as device technologies improve. Importantly, although advances in device bandwidth and integration density can shift the accessible performance regime, they are not prerequisites for scaling the computational capacity within a given generation of chiplet technology. This distinction offers a route towards large-scale photonic computing systems assembled from modular, independently fabricated and tested components, rather than relying exclusively on increasingly complex monolithic optical circuits.

Beyond scalability, an important implication of our architecture is the decoupling of computational functionality from the physical implementation of the photonic circuit. The optical hardware provides a common matrix-computing primitive, whereas the computational model is defined by the operands, nonlinear functions and feedback implemented through software and electronic control. This separation allows the same hardware to accommodate evolving neural-network architectures and fundamentally different computational paradigms without requiring the redesign of photonic circuits. Furthermore, the ability to compensate for analog imperfections algorithmically, or to exploit intrinsic fluctuations as computational resources, suggests that the physical properties of analog photonic hardware can be incorporated into the design of computational algorithms rather than treated solely as limitations. Such hardware--software co-design could provide a foundation for versatile photonic computing platforms, moving beyond application-specific optical accelerators.

We envision photonic computing not as a replacement for electronic computing, but as an extension of its capabilities. Photonics provides intrinsic parallelism for streaming linear operations, whereas electronics offers memory, programmable control, nonlinear processing and numerical precision. By exposing photonic arithmetic as a software-defined computing primitive, computational workloads can be partitioned between these complementary physical domains according to their arithmetic intensity, data-movement requirements and tolerance to analog errors. The advantages of such heterogeneous computing systems should therefore be evaluated at the workload level, accounting for data conversion, memory access, digital error mitigation and communication overheads, rather than considering optical arithmetic efficiency in isolation.

Perhaps the most consequential implication of our architecture is the opportunity to embed photonic computation directly into the networks connecting electronic processors. Electronic in-network computing has demonstrated the benefits of offloading collective operations to network switches and network interface cards~\cite{INC1,N39,INC2,INC3}, and optical approaches to distributed aggregation have begun to emerge~\cite{B10}. Our architecture extends this concept towards programmable matrix computation by exploiting the optical signals and devices already used for communication. In conjunction with emerging optical input/output and co-packaged optics technologies~\cite{B7,B8}, optical networking chiplets could therefore provide not only communication bandwidth but also distributed computational capacity. Performing arithmetic on data within the interconnect fabric could reduce the need to move intermediate data to dedicated accelerators, opening new opportunities for the joint optimization of computation and communication in large-scale AI systems. Quantifying these benefits will require comparisons with electronic accelerators and electronic in-network computing, including the costs of allocating communication resources to computation.

Several technological and architectural developments are needed to realize this vision. Whereas our prototype demonstrates communication--computation switching along a common optical path, distributed operation will require synchronization between independently clocked computing nodes and coordinated management of optical routing, wavelengths and computational workloads. Improved radio-frequency packaging and channel equalization will be required to exploit the full bandwidth and parallelism of the photonic chiplets. Integrating receivers that accumulate optical products before digitization could further reduce readout bandwidth and energy consumption. Addressing these challenges will require the coordinated development of photonic devices, electronic circuits, computing algorithms and network architectures.

Ultimately, by combining the scalability of optical networking with the programmability of a computing system, our approach opens a pathway towards optical in-network computing, in which electronic and photonic processors cooperate within a shared computing infrastructure. In this paradigm, optical networks could evolve from conduits for information exchange into active computational fabrics, bringing communication and computation together at the system level.

\section{Methods}

\paragraph{Chiplets}

The membrane DML arrays and the silica PLC MZI mesh were fabricated in our in-house facilities. The membrane DMLs were fabricated as described in refs~\cite{N20,N21}. An InP-based wafer with multiple quantum wells was directly bonded to a thermally oxidized Si substrate, and the active region was buried in an InP membrane by regrowth. A lateral p-i-n junction for current injection was formed by ion implantation and thermal diffusion, and distributed-feedback gratings set the lasing wavelength of each laser. Six lasers were integrated on one chiplet, and the fibre-coupled outputs of the lasers used were combined by a 4:1 optical coupler. The PLC MZI mesh was fabricated as described in ref.~\cite{N19}. Silica-based waveguides were formed on a Si substrate, and thermo-optic phase shifters were formed by thin-film heaters on the waveguides; the 8$\times$8 mesh in the Clements arrangement~\cite{N6} was calibrated by learning its transfer matrix. The silicon receiver chiplet integrates MZMs, microring demultiplexers with thermal tuners, and 16 germanium photodetectors. The DACs of the RFSoC drive the DMLs directly, without RF amplifiers. The output of each DML is 0 dBm after fibre coupling. The 1:4 splitter costs 6 dB, and the receiver chiplet adds about 3 dB at its edge coupler, 6 dB at its splitter, 6 dB at the MZM and 0.5 dB at the microring filter. In the present set-up, this loss is compensated by an optical amplifier. Analog integrating receivers and integrated transimpedance amplifiers are expected to allow operation without the optical amplifier.

\paragraph{Computing set-up}

The set-up comprises DMLs biased at 8--12 mA by a current source and driven by DACs of a Xilinx ZCU208 RFSoC; the receiver MZM driven by a second DAC; microring demultiplexers and MZM bias tuned by on-chip heaters; an erbium-doped fibre amplifier to compensate for the chain loss. Photodetector outputs sampled by ADCs of the same RFSoC. The electrical-to-optical and optical-to-electrical conversions were performed at 4 GSa/s by the DACs and ADCs of the RFSoC. Because of the limited analog bandwidth of the SMA-output daughterboard, the experimental data were oversampled with 4--8 samples per symbol. The chips are contacted by radio-frequency probes, which limit the set-up to four DML inputs and four photodetector outputs. Three DMLs and three photodetectors are connected to the DACs and ADCs of the RFSoC for computing, and the fourth DML and photodetector to an arbitrary waveform generator and a sampling oscilloscope for measurements at high symbol rates (Supplementary Fig. 17). The limit is set by probing, not by the chiplets (six wavelengths per transmitter, 16 photodetectors per receiver), and can be removed by packaging.

\paragraph{FPGA engine}

The engine consists of a loader that writes operand blocks received by DMA into two banks of operand memories (8-bit codes) and scale memories (per group); a sequencer generating the encoded symbol streams; per-lane look-up tables; delay line (0--2039 samples); receive window with signed integration per symbol; group accumulator; nonlinear units; multi-lane grid (4 row lanes $\times$ 4 column lanes $\times$ 8 receive units); and sparse index memory. Every version was verified bit-exactly against a product model in RTL simulation; a single-lane build uses 17\% of the look-up tables and 17\% of the block RAM.

\paragraph{Signed computation, tiling and calibration}

Each signed MAC is computed from four symbols on the transmitter and the receiver modulator, whose readings are combined so that the result carries the sign of the product and the offsets and slow drifts of the analog path cancel. Every group of A and X is normalized by its own maximum and sent as 8-bit codes. The FPGA multiplies the optical partial sum of each group by its two scales and accumulates the results over the groups. Operands are written once per call into on-chip memories in two banks so that the next block loads while the current one is played, and the host sends ($M + N$)K bytes per product instead of the symbol stream. The latency and the delay between the two modulators are searched on the measured matrix error, the operating point of the laser on the microring edge is chosen on its measured linearity, and the link gain is tracked by 64 pilot columns of known values appended to every call. A nonlinear unit applies sign or leaky integrate-and-fire functions to each output and feeds it back as the next input without the host.

\paragraph{Sparse execution}

Each group of G weights of A keeps its $n$ = 16 largest entries. The values stream on the transmitter as usual, their positions are stored in an index memory of 4, 8, or 16 bits per entry, and the sequencer gathers the matching entries of X from the operand memory for the receiver modulator so that every readout still integrates 16 products. On a 64 $\times$ 1024 $\times$ 256 product, the error stayed at 9--16\% of the maximum for every density, at or below that of the dense product (15--25\%).

\paragraph{Throughput}

The wall, host, transfer, FPGA and optical times were measured per call. For products above 6.7 $\times$ 10$^{\text{7}}$ MACs, the end-to-end throughput of one lane increases with the size of a call and reaches 87\% of the optical limit, which is set by the symbol rate, the four-symbol code and the gap of four symbols per group. For large calls, the optics occupies 86--87\% of the wall time, the FPGA 2\%, the transfer 6--9\% and the host 3--5\% (Fig. 2h), and the measured times per sample of full models follow the number of optical MACs (Supplementary Table 11). At a nominal symbol rate of 4 GBaud, each lane would provide a peak throughput of 1 GMAC/s. A four-lane configuration would therefore achieve 4 GMAC/s, or 3.76 GMAC/s including the inter-group gaps. With three lanes, the wall time of a 256 $\times$ 1024 $\times$ 256 product decreased by 1.9 times because the host and transfer overheads do not yet scale. TOPS = 2MNf$_{\text{sym}}$/c. The power model of Fig. 6 counts the laser power delivered to every wavelength--lane pair, the modulators and the operand memory, one 5-bit DAC per modulator at the symbol rate, one photodetector readout (0.4 pJ) and one 8-bit ADC per photodetector at $f_{\mathrm{sym}}/(cG)$, and one microring heater per wavelength--lane pair (0.5 mW after post-fabrication trimming), with $c$ = 4 and $G$ = 64 for all configurations. The energy per sample of the converters increases with the sampling rate; it was fitted to reported CMOS converters (energy per sample proportional to approximately the 1.25th power of the bandwidth), giving 0.03, 0.26 and 0.61 pJ for a 5-bit DAC at 10, 50 and 100 GS/s and 0.12 pJ for an 8-bit ADC at 10 GS/s (Supplementary Note 7).

\paragraph{Error measurement}

Random products (W: 64$\times$K, X: K$\times$256, uniform in [$-$1, 1]) are repeated three times through the inference path; each output error divided by $\surd$(G$\Sigma_{\text{t}}$(s$_{\text{x,t}}$s$_{\text{w,t}}$)$^{\text{2}}$) gives samples of $\sigma_{\text{mac}}$; the random part from differences between repeats; the systematic part from the mean over repeats.

\paragraph{Error tolerance}

Group quantization used the maximum of each group and 8-bit codes with $G$ = 8--64. Each call contained 64 pilot columns of known value. SPARC~\cite{SPARC1} used blocks of 16 activation vectors. The column mean and the block representative were computed digitally, and the residual was quantized per group. The adapters had rank 4 per layer ($y \mathrel{+}= BAx$) and were trained for 40 steps (benchmarks) or 300 steps (in-situ study) by self-distillation from the digital model, with the forward products computed on the processor.

\paragraph{Repeated measurements}

Unless otherwise indicated, hardware results were obtained from repeated measurements under identical conditions. Extended Data Table 1 gives the mean and standard deviation of the repeated measurements, and the figures show the mean and the range (minimum to maximum) unless otherwise stated. Comparisons between methods use series in which all methods were measured under the same conditions.

\paragraph{Communication mode and switching}

A PRBS transmitter and a bit-error counter were added to the FPGA engine on the same DACs and ADCs. The transmitter maps PRBS-7, -15 or -31 onto NRZ levels at symbol rates up to 4 GBaud; the measurements here used PRBS-7 at 2 GBaud. The receiver decides one sample per symbol with a programmable threshold, and a self-synchronizing checker locks to the received sequence and then counts the errors against a local copy so that no latency setting is needed. The levels, the threshold, and the decision sample were set from an eye captured through the same path. The counts are taken before error correction at the optimal threshold, 10 s per band (100 s in the first round of the switching sequence and 10 s in each later round). Each band was measured with only its laser on, with its microring tuned to the slope of its resonance. A counter of the FPGA clock (2 ns) recorded a mark written at each switch and the first lock after it. The electronic switching time is the time from the register write that hands the DAC to the transmitter to the first locked bit. After each switch to the compute mode, $\sigma_{\text{mac}}$ was measured with random products (64 $\times$ 256 $\times$ 64, $G$ = 8), first with the gain of the previous compute session and then after a gain calibration.

\paragraph{Probabilistic computing on the board}

For Max-Cut, the on-board loop used a sign table with the outputs $\pm a$, and the noise of the FPGA was set to zero. The amplitude $a$ was raised in 20 stages of 50 iterations, and four runs were made. For Monte Carlo inference, the perceptron (196-512-512-10) of Supplementary Note 17 was run on Fashion-MNIST with the group correction on every product, and the same inputs were inferred $R$ times. The calibration was measured by the expected calibration error with 15 bins, and MNIST images were detected as out of distribution by the mutual information.

\paragraph{Workloads}

MLP, CNN, ViT and MLP-Mixer were trained digitally on Fashion-MNIST or CIFAR-10 and mapped without modification. ResNet-20 was run with all 22 convolutional and linear layers on the processor (40.8 MMAC per image). The character-level GPT (3.3 $\times$ 10$^{\text{6}}$ parameters) was trained on the Shakespeare text. GPT-2, OPT-125M, and BERT-tiny were taken from the Hugging Face hub. The perplexity was evaluated on the first 256 WikiText-2 tokens and the sentiment on the 872 SST-2 development sentences. The spiking perceptron for MNIST was a 196-256-256-10 leaky integrate-and-fire (LIF) network with four time steps. The speech network used log-mel spectrograms of 40 $\times$ 101 from Google Speech Commands v2 and two recurrent LIF layers of 256 neurons, processed in batches of 128; the network with input and output layers on the processor was evaluated on all 11,005 test clips and the network with every product on the processor on 1,000 clips. Image search used 64-dimensional ResNet-20 features of the 50,000 CIFAR-10 training images. Image filters were applied by im2col to 20 photographs. The CarRacing policy was a convolutional neural network trained by imitation of an expert policy. The Ising machine used a 128-node Max-Cut instance with 4,048 edges, and the spiking reservoir had 160 LIF neurons.

\section{Extended Data}

\begin{table*}[tbp]
\setcounter{table}{0}
\caption{\textbf{Task performance on the processor.} Optical: mean $\pm$ standard deviation of 2--8 repeated measurements (values without $\pm$ are single runs, ranges are given where a single number would hide the spread) with every listed product computed on the processor. Digital: the same model and inputs in floating point. *best of 300 greedy restarts.}
\scriptsize
\begin{tabular}{p{0.163\textwidth}p{0.163\textwidth}p{0.163\textwidth}p{0.163\textwidth}p{0.163\textwidth}p{0.163\textwidth}}
\hline
\textbf{Domain} & \textbf{Model} & \textbf{Data} & \textbf{Metric} & \textbf{Optical} & \textbf{Digital} \\
\hline
Classification & MLP & Fashion-MNIST & Accuracy (\%) & 85.7 $\pm$ 1.3 & 87.8 \\
 & CNN & Fashion-MNIST & Accuracy (\%) & 91.5 $\pm$ 0.6 & 92.8 \\
 & ViT & CIFAR-10 & Accuracy (\%) & 56.9 $\pm$ 0.9 & 56.6 \\
 & MLP-Mixer & CIFAR-10 & Accuracy (\%) & 62.0 $\pm$ 1.3 & 66.0 \\
 & ResNet-20 (22 layers optical), adapters + SPARC & CIFAR-10 & Accuracy (\%) & 87.0 $\pm$ 0.7 & 92.5 \\
 & MLP, 6.25\% weights (sparse engine) & MNIST / Fashion-MNIST & Accuracy (\%) & 96.6 $\pm$ 0.2 / 87.8 $\pm$ 0.3 & 98.4 / 89.5 \\
Language & character-level GPT & Shakespeare & Perplexity (lower is better) & 23.5 $\pm$ 1.5 & 21.3 \\
 & GPT-2 (124M), released weights & WikiText-2, 256 tokens & Perplexity & 104.3 $\pm$ 10.4 & 51.8 \\
 & GPT-2 (124M), noise-aware weights & WikiText-2, 256 tokens & Perplexity & 54.8 $\pm$ 5.6 & 50.2 \\
 & GPT-2 (124M), adapters & WikiText-2, 256 tokens & Perplexity & 55.2 $\pm$ 5.1 & 51.3 \\
 & OPT-125M, released weights & WikiText-2, 256 tokens & Perplexity & 57.8 $\pm$ 4.7 & 46.7 \\
 & OPT-125M, noise-aware weights & WikiText-2, 256 tokens & Perplexity & 54.0 $\pm$ 1.3 & 47.8 \\
 & BERT-tiny & SST-2 (872 sentences) & Accuracy (\%) & 81.5 $\pm$ 0.4 & 83.0 \\
Speech & recurrent SNN, input/output layers optical & Speech Commands v2, 35 words (11,005 clips) & Accuracy (\%) & 83.5 $\pm$ 0.3 & 85.8 \\
 & Recurrent SNN, every product optical & Speech Commands v2 (1,000 clips) & Accuracy (\%) & 79.8 $\pm$ 3.0 & 86.9 \\
Retrieval & Image search, 1,024 $\times$ 50,000 & CIFAR-10 features & precision@10 (\%) & 91.6 $\pm$ 1.9 & 91.7 \\
 & Two-stage search (5,000 candidates re-ranked) & CIFAR-10 features & Recall of exact top 10 (\%) & 99.95 & 100 \\
Imaging & Image filters (blur / Sobel / sharpen) & Imagenette, 20 photos & PSNR (dB) & 36.3 / 23.6 / 11.9 & --- \\
Generation & VAE decoder & Fashion-MNIST & Images (Fig. 4b) & --- & --- \\
Control & Convolutional policy, frame by frame & CarRacing & Action agreement (\%) / reward & 91.6 $\pm$ 3.3 / 520--600 & 100 / 523 \\
On-board loop & Ising machine (sign + noise) & Max-Cut, 128 nodes, 4,048 edges & Cut value & 2,289--2,293 & 2,294* \\
 & Spiking reservoir (LIF) & --- & Accuracy (\%) & 77.0 $\pm$ 0.5 & 77.0 \\
Probabilistic computing & Ising annealing, optical error as the only noise (p-bits) & Max-Cut, 128 nodes, 4,048 edges & best cut value & 2,276 $\pm$ 1 & 2,294* \\
 & Monte Carlo inference, 32 repeated passes & Fashion-MNIST & expected calibration error (\%), lower is better & 1.1 (one pass: 2.7) & 1.8 (deterministic) \\
 & out-of-distribution detection, 16 passes & Fashion-MNIST vs MNIST & AUROC & 0.84 & --- \\
Training & SNN from scratch, forward on optics & MNIST & Accuracy (\%) & 93.9 $\pm$ 0.2 & 95.3 \\
 & Rank-4 adapters, label-free, in situ & Fashion-MNIST & Accuracy (\%) & 88.6 $\pm$ 0.9 & 90.7 \\
\hline
\end{tabular}
\end{table*}

\section{Data availability}

The data that support the findings of this study --- measured products and errors, accuracies and perplexities of every hardware run, and the values plotted in the figures --- are available from the corresponding authors on reasonable request. The benchmark datasets are publicly available: MNIST (\url{https://yann.lecun.com/exdb/mnist/}), Fashion-MNIST (\url{https://github.com/zalandoresearch/fashion-mnist}), CIFAR-10 (\url{https://www.cs.toronto.edu/~kriz/cifar.html}), Google Speech Commands v2 (\url{https://www.tensorflow.org/datasets/catalog/speech_commands}), the SST-2 development set of GLUE (\url{https://gluebenchmark.com/}), and WikiText-2 (\url{https://huggingface.co/datasets/Salesforce/wikitext}); all were obtained through torchvision, torchaudio, or the Hugging Face hub. The pretrained models are available from the Hugging Face hub: GPT-2 (\url{https://huggingface.co/openai-community/gpt2}), OPT-125M (\url{https://huggingface.co/facebook/opt-125m}), and BERT-tiny fine-tuned on SST-2 (\url{https://huggingface.co/M-FAC/bert-tiny-finetuned-sst2}). The 128-node Max-Cut instance is an Erd\H{o}s--Rényi graph with edge probability 0.5 generated with a fixed seed; its adjacency matrix is available from the corresponding authors on reasonable request.

\section{Code availability}

The FPGA designs and the software used in this study are available from the corresponding authors on reasonable request.

\section{Author contributions}

M.N. and H.N. contributed equally to this work. M.N. and H.N. conceived the concept and led the study. M.N. designed, fabricated and characterized the PLC MZI mesh. M.N. and H.N. designed the silicon receiver chip and characterized it with T.S. and Sh.K. H.N. designed the membrane devices, and T.S., Sh.K., N.-P.D. and T.F. fabricated and characterized them. Y.F. and H.K. devised the SPARC method, and M.N. implemented it on the FPGA and the optics. M.N. and S.K. proposed the error-mitigation methods, including self-distillation, adapters (aLoRA) and group quantization, and carried out the simulations and the optical implementation. M.N. led the FPGA implementation of the system. T.T., H.N. and M.N. acquired the funding. T.H., S.M. and T.T. supervised the research. M.N. wrote the manuscript with input from all authors. All authors discussed the results.

\section{Competing interests}

NTT, Inc. has filed patent applications on the SPARC method and on the photonic processor described in this work. The authors declare no other competing interests.

\section{Acknowledgements}

This work was supported by JST CREST Grant Number JPMJCR24R4, Japan, and partially by JSPS KAKENHI Grant Number JP22H05194, Japan. We thank F. Sugimoto for experimental assistance, and S. Kita, A. Shinya and J. Terada for fruitful discussions.

\clearpage
\end{document}